\documentclass[aps, pra, reprint, twocolumn, superscriptaddress, svgnames]{revtex4-2}
\usepackage[T1]{fontenc}
\usepackage{relsize, xcolor, amssymb, amsmath, graphicx}

\begin{document}
\title{Magnonic Electron Micro-Optics for Ultrafast Transmission Electron Microscopy}

	\author{J. Schultz}
    \email{j.schultz@ifw-dresden.de}
	\affiliation{Leibniz Institute for Solid State and Materials Research Dresden, Helmholtzstra{\ss}e 20, 01069 Dresden, Germany.}

    \author{M. Herzog}
	\affiliation{Leibniz Institute for Solid State and Materials Research Dresden, Helmholtzstra{\ss}e 20, 01069 Dresden, Germany.}

    \author{A. Lubk}
	\affiliation{Leibniz Institute for Solid State and Materials Research Dresden, Helmholtzstra{\ss}e 20, 01069 Dresden, Germany.}
	\affiliation{Institute of Solid State and Materials Physics, TU Dresden, Haeckelstra{\ss}e 3, 01069 Dresden, Germany.}

    \author{A. Alfonsov}
	\affiliation{Leibniz Institute for Solid State and Materials Research Dresden, Helmholtzstra{\ss}e 20, 01069 Dresden, Germany.}

    \author{N. Gauquelin}
	\affiliation{Electron Microscopy for Materials Research (EMAT) University of Antwerp Groenenborgerlaan 171, 2020 Antwerp, Belgium}

    \author{J. Verbeeck}
	\affiliation{Electron Microscopy for Materials Research (EMAT) University of Antwerp Groenenborgerlaan 171, 2020 Antwerp, Belgium}

    \author{I. Soldatov}
	\affiliation{Leibniz Institute for Solid State and Materials Research Dresden, Helmholtzstra{\ss}e 20, 01069 Dresden, Germany.}

\begin{abstract}
Ultrafast transmission electron microscopy (UTEM) combines sub-nanometer spatial resolution with femtosecond temporal resolution and has emerged as a powerful dynamic imaging technique for studying ultrafast transient processes on atomic length scales. Here, we present an approach to achieve sub-nanosecond time resolution in UTEM using a \textmu m-sized magnetic deflector. The electron-beam chopper can be tuned into magnetic-resonance operation, enabling beam deflection at frequencies of several GHz. The capabilities of the approach are demonstrated by probing the current-driven gyration of a vortex core in a \textmu m-sized soft-magnetic island.
\end{abstract}

\maketitle
\renewcommand{\figurename}{Fig.}
\section{Introduction}
Over the last decades, ultrafast transmission electron microscopy (UTEM) has developed into an established technique that provides time resolution down to the sub-femtosecond range while maintaining the high spatial-resolution capabilities of modern transmission electron microscopes (TEMs) \cite{doi:10.1073/pnas.0502607102, FEIST201763, HOUDELLIER2018128}. Consequently, valuable insights into physical phenomena occurring on different timescales have been gained, including surface plasmons \cite{Barwick2009, doi:10.1126/science.1213504}, acoustic waves \cite{Cremons2016, PARK20097}, and magnetization dynamics \cite{PhysRevX.8.031052, Moeller2020, REISBICK2022, REISBICK2023}.\\
The most commonly used UTEM setup employs pulsed electron guns driven by femtosecond laser pulses synchronized with a sample stimulus \cite{HOUDELLIER2018128, FEIST201763}. Although sub-femtosecond time resolution can be achieved with this technique \cite{FEIST201763, Gaida2024, HOUDELLIER2018128}, it is not ideally suited for probing processes on the nanosecond timescale or slower. The reasons include the limited pulse repetition rate, high technical complexity, and associated costs. The limited pulse repetition rate of $\approx$ 1--10\,MHz \cite{HOUDELLIER201926}, in combination with a low number of electrons per pulse (required to maintain beam quality \cite{HOUDELLIER201926}), leads to long acquisition times, resulting in signal-to-noise limitations as well as microscope- and sample-stability issues. To acquire time-resolved datasets in the nanosecond regime more effectively, alternative techniques have therefore been developed recently. In particular, time-resolved detectors \cite{Llopart_2022} and ultrafast beam choppers based on microwave striplines and cavities \cite{VERHOEVEN2018, Lassise2012, REISBICK2022, REISBICK2023} have matured. These setups partially mitigate the disadvantages of pulsed electron guns at moderate timescales; however, they still offer limited time resolution, are technically complex, and require substantial modifications of the TEM column.

To overcome these constraints, we demonstrate an alternative approach based on miniaturized electron-optical elements that can, in principle, enable ultrafast beam blanking, focusing, and complex beam manipulation such as aberration correction, depending on device complexity. Although both miniaturized magnetic and electrostatic electron optics exist \cite{Harrison.2015, Huber.2022, Lutsch.2002, Shedd.1993}, previous designs did not allow UTEM applications with sub-nanosecond time resolution. While electrostatic approaches suffer from insufficient electric fields (and thus insufficient deflection power) at the elevated electron velocities prevalent in TEMs, the switching speed of previously demonstrated miniaturized magnetic electron optics was limited to 100\,MHz \cite{Huber.2022}, mostly due to the high inductance of their magnetic pole pieces as a consequence of insufficient miniaturization.\\
In this work, we realize miniaturized magnetic electron optics for high electron-beam energies that are switchable on sub-nanosecond timescales, in principle enabling UTEM applications with temporal resolution in the picosecond range. We stack a ferromagnetic layer acting as a pole piece on top of a current-carrying metal track, thereby forming miniaturized electromagnets arranged as multipoles via photolithography. With lateral pole pieces measuring several tens of \textmu m across and several hundred nm high, spin-wave excitations can be leveraged to resonantly drive the pole pieces. These excitations enable the devices to maintain high optical power even at frequencies of several GHz.\\
This approach was used to fabricate various geometries of miniaturized magnetic dipoles. By constructing a custom-made high-frequency TEM holder, we integrated them into different planes of a TEM column using existing aperture ports. We subsequently characterized them in terms of spin-wave resonances, switching speed, and optical power, with a focus on their application as an ultrafast beam chopper for UTEM.
Finally, we carried out a time-resolved proof-of-concept UTEM experiment that resolves the dynamics of a magnetic Landau pattern.
\section{Results}
\subsection{Working Principle and Design}
The micro-optical elements (see Fig.\,1\,(a,\,b) for a schematic and a scanning electron microscope (SEM) micrograph of a dipole deflector) are fabricated on the wafer scale. On a silicon (Si) wafer, copper (Cu) conducting paths hosting soft-magnetic permalloy (Py) pole pieces on top are structured by photolithography and sputter-coating techniques. Subsequently, an aperture hole is etched through the Si wafer from the backside (see Sec.\,\ref{Sec:Methods} for details).\\
\begin{figure}
\includegraphics[width=0.475\textwidth]{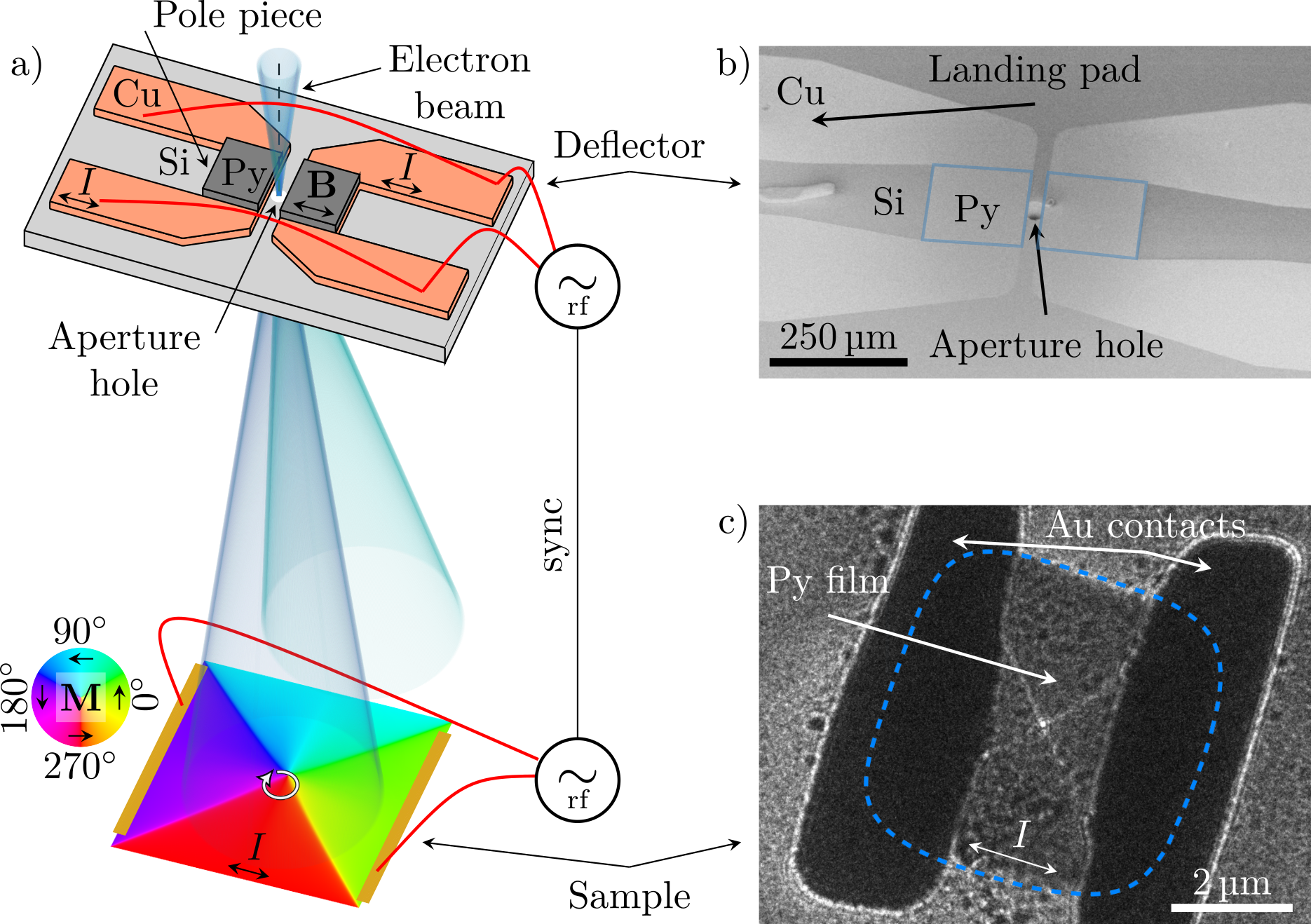}
    \caption{Scheme of the experimental setup. (a) The 300\,keV electron beam of the TEM is periodically swept onto the sample by a beam deflector synchronized with an RF bias that drives magnetization dynamics in the sample. The simulated Landau pattern at the bottom illustrates the sample ground state. (b) SEM image of the ultrafast beam chopper, consisting of Cu electrodes and Py pole pieces structured around an etched aperture hole on a Si wafer. (c) Lorentz TEM micrograph of the investigated permalloy thin film. The sample exhibits a Landau-like magnetization pattern in zero magnetic field and can be electrically biased via deposited Au contacts.}
    \label{fig:scheme}
\end{figure}
The chips produced in that way are then electrically contacted via wire bonding to a printed circuit board (PCB). A 50\,$\Omega$ series resistor is added on the PCB, which, together with the negligible impedance of the Cu strip, provides radio-frequency (RF) impedance matching. The PCBs can be mounted on two different custom-built TEM holders: (i) a TEM sample holder and (ii) a TEM aperture holder compatible with standard TEM aperture ports of a FEI Titan$^3$ 80-300 double-corrected TEM (see Supplementary Information for a scheme of the deflector integrated into the condenser system of the TEM). Coaxial cables run from miniaturized coaxial connectors soldered to the PCB to vacuum-tight SubMiniature version A (SMA) feedthroughs in the backplates of the holders. The SMA connectors in the backplates are then connected to a signal generator. This enables driving currents of several hundred mA through the Cu strips at GHz frequencies, with the maximum current limited by power dissipation in the impedance-matching resistors.
The magnetic Oersted field generated by this current magnetizes the pole pieces perpendicular to the electron beam. The field generated, amplified, and directed by the pole pieces deflects the electron beam via the Lorentz force (see Fig.\,\ref{fig:scheme}\,(a)).\\

Using this approach, various planar multipole designs\,---\,such as dipoles, quadrupoles, and higher-order multipoles with arbitrarily shaped pole pieces\,---\,can be fabricated with high precision (see, e.g., Fig.\,2\,(a) for a dipole with a closed yoke). While dipoles provide fast one-dimensional deflection, quadrupoles can be used as vector magnets (2D deflectors) or line-focusing elements (stigmators). Higher-order multipoles can potentially be applied in hardware aberration correctors.
\subsection{Switching Properties}
The fabricated lateral dimensions of the magnetic pole pieces are in the range of 10\,--\,100\,\textmu m. Together with a height of $h=800\,\text{nm}$, this ensures soft-magnetic switching at low frequencies ($<1\,$MHz) and gives rise to ferromagnetic resonances at GHz frequencies.\\
\begin{figure}[!ht]
    \includegraphics[width=0.48\textwidth]{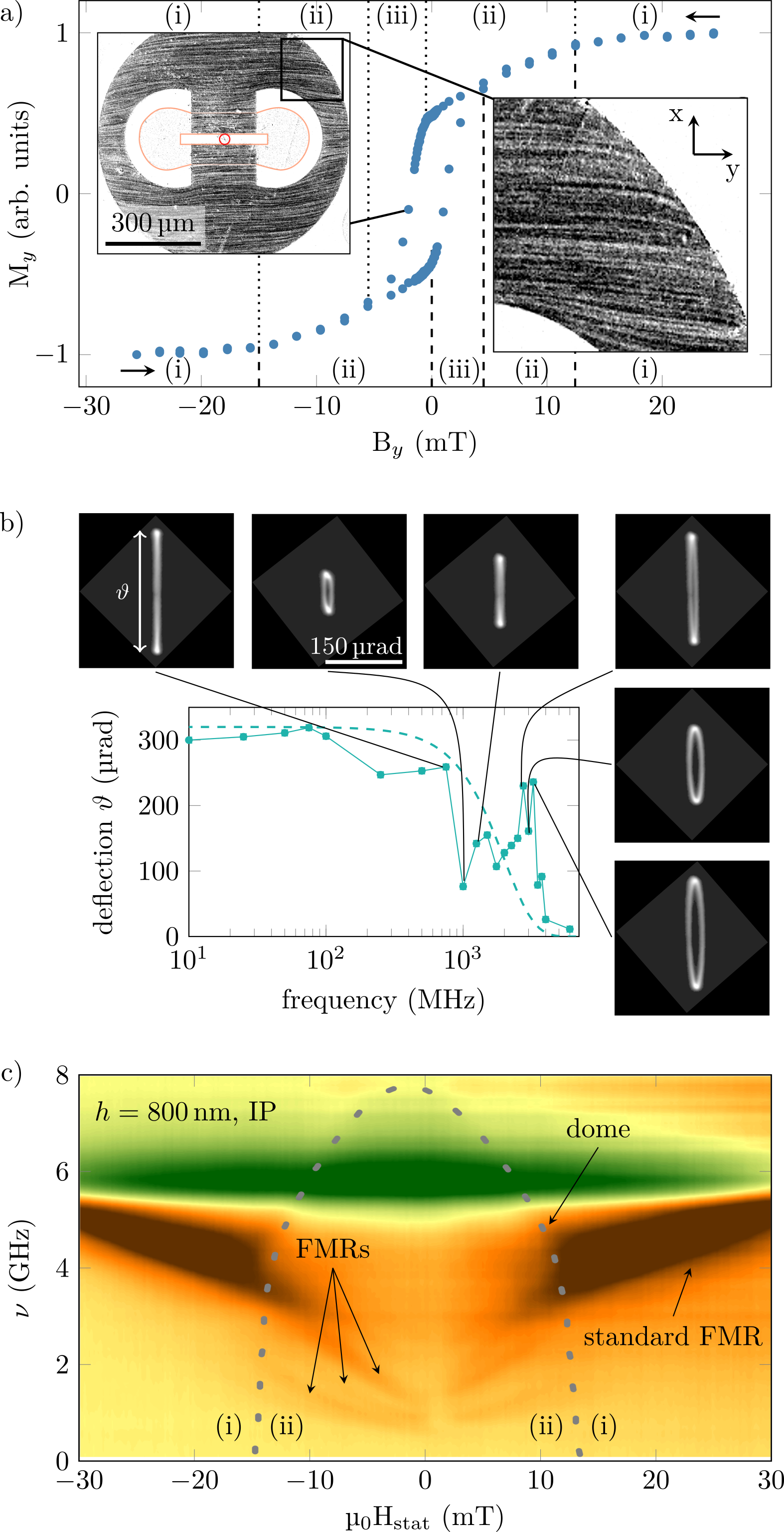}
    \caption{(a) Hysteresis of the pole pieces of a dipolar deflector with a yoke, revealing a remanent state of weak OOP stripe domains and soft-magnetic switching. The left inset shows a MOKE micrograph of the pole pieces at B$_y = -2\,\mathrm{mT}$. The orange structure marks the Cu conducting path and the red marking highlights the aperture hole. (b) High-frequency switching characteristics of the dipolar deflector (same pole-piece geometry as in (a)), driven \textit{in situ} by sinusoidal currents at different frequencies while measuring the electron deflection $\vartheta$ in the TEM at an acceleration voltage of 80\,kV. The deflection power shows several minima and maxima in the GHz regime, which correspond to resonant magnon modes in the pole pieces. The dashed line indicates the overall band limit of the setup without resonances. (c) FMR measurement of a dipolar deflector (same pole-piece geometry as in (a)).}
    \label{fig:char}
\end{figure}
These properties are verified by (i) magneto-optical Kerr effect (MOKE) microscopy to determine the remanent magnetic state and low-frequency hysteresis of the pole pieces, (ii) frequency-dependent electron-deflection (ED) measurements with the devices integrated into the sample plane of the TEM, and (iii) ferromagnetic resonance (FMR) measurements (see Sec.\,\ref{Sec:Methods} and Supplementary Information for further details on MOKE, ED and FMR).\\
MOKE measurements of the Py pole pieces reveal so-called weak out-of-plane (OOP) stripe domains as the remanent magnetization (see the left inset in Fig.\,\ref{fig:char}\,(a)). They consist of few-\textmu m-wide domains with collinear but opposite OOP magnetization that form when the Py film exhibits weak OOP anisotropy \cite{Hubert1998}. The in-plane magnetization reversal curve extracted from the MOKE contrast shows particularly soft-magnetic switching with three distinct regions. In region (i), below $-15\,$mT and above $13.5\,$mT, the pole piece is completely magnetized in plane. In region (ii), between $-15\,$mT and $0\,$mT (increasing field) and between $13.5\,$mT and $-1\,$mT (decreasing field), the magnetization direction of neighboring stripe domains tilts out of plane in opposite directions, thereby decreasing the in-plane magnetization. In region (iii), between $0\,$mT and $4.5\,$mT (increasing field) and between $-1\,$mT and $-4.8\,$mT (decreasing field), the stripe domains flip their in-plane orientation one by one, resulting in an abrupt change of the in-plane magnetization (see Fig.\,\ref{fig:char}). This proceeds until all domains are flipped and the magnetization fully realigns in plane with the external field, now corresponding to region (ii) on the other side of the hysteresis.\\
The ED measurements (Fig.\,\ref{fig:char}\,(b)) show a constant deflection power below 1\,GHz that is eventually damped to zero at the highest measured frequency of several GHz. In the frequency regime above $\approx 1$\,GHz, the micro-optics exhibit resonances in the deflection amplitude (see Fig.\,\ref{fig:char}\,(b)). At specific frequencies (e.g., 2.75\,GHz), the deflection power becomes comparable to that at low frequencies, extending the viable operating range of the UTEM setup. Additionally, the dipolar deflector, which nominally deflects the electron beam only along one dimension, also deflects the beam in the perpendicular direction at these resonance frequencies.\\
To further elucidate the nature of these resonances, we performed FMR measurements on micro-optics with the same in-plane geometry as shown in Fig.\,\ref{fig:char}\,(a). As can be seen in Fig.\,\ref{fig:char}\,(c), the pole pieces exhibit a standard FMR response expected for a Py film over a broad range of applied fields. At lower magnetic fields ($\text{\textmu}_0\text{H}_{\text{stat}}\lessapprox 15\,$mT), however, additional sharp resonances are visible for both in-plane (IP) and out-of-plane (OOP) orientations of $\text{\textmu}_0\text{H}_{\text{stat}}$ as well as for different pole-piece heights $h$ (see Extended Data Fig.\,\ref{fig:fmr_thickness}). Comparison of Fig.\,\ref{fig:char}\,(c) ($h=800\,\text{nm}$, IP configuration) with the MOKE measurements suggests that the field range of the additional low-field resonances corresponds to the stripe-domain regimes (ii)\,--\,(iii)\,--\,(ii) of the magnetization reversal in Fig.\,\ref{fig:char}\,(a). This indicates that the observed resonances result from the interaction of stripe domains with microwave radiation. Interestingly, a similar result was observed in Ref.\,\cite{Wang2025}, where the authors measured and calculated the ferromagnetic-resonance response of permalloy films with engineered stripe-domain structure. Importantly, the observed FMR resonances occur at similar frequencies as those in the ED measurements (corresponding to $\text{\textmu}_0\text{H}_{\text{stat}}=0\,$mT), suggesting that these are the same phenomenon and that ferromagnetic resonance is responsible for the enhanced deflection at GHz frequencies. Remaining differences in the excitation frequencies are attributed to slight variations of the sample geometry (different samples with same geometry were used for ED and FMR measurements). Another reason could be excitation in the linear (small precession angles of magnetic moments in FMR measurements) and non-linear (strong precession angles of magnetic moments in ED measurements) FMR regime due to different excitation strengths.\\
Since such a resonance is a precession of the magnetization, which implies a circular motion of the magnetization projection in the structure plane, it is likely responsible for the additional perpendicular deflection of the electron beam seen in Fig.\,\ref{fig:char}\,(b). According to Ref.\,\cite{Wang2025}, different modes, including acoustic domain-wall resonances and surface-canting modes, may coexist in the stripe-domain regime and lead to complex multi-peak resonance spectra in FMR measurements. Finally, Fig.\,\ref{fig:fmr_thickness} of the Extended Data shows a noticeable dependence of the resonance-branch frequencies on the pole-piece height $h$, in line with Ref.\,\cite{Wang2025}, suggesting that the desired deflection frequency for a particular UTEM setup can be tuned by modifying the micro-optics geometry.
\subsection{Ultrafast TEM}
\begin{figure}[!hb]
        \includegraphics[width=0.48\textwidth]{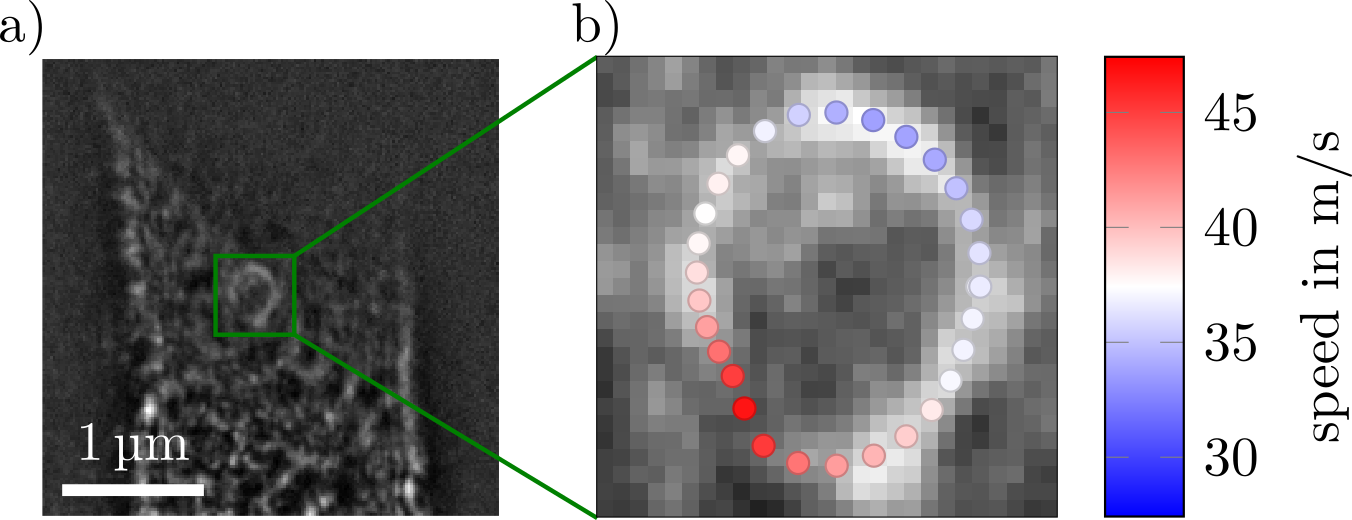}
        \caption{Velocity of the vortex-core motion derived from the intensities in the time-resolved LTEM images. (a) Time-averaged image of the time-resolved dataset. (b) Velocity distribution along the trajectory of the gyrating vortex core.}
        \label{fig:speed}
\end{figure}

To demonstrate the capabilities of the developed deflectors, we incorporated them into a UTEM setup that enables time-resolved imaging of the current-induced gyration of a magnetic vortex core in the center of a Landau pattern in a permalloy thin film with dimensions $5\,\text{\textmu m}\times 5\,\text{\textmu m}\times 33\,$nm (see Fig.\,1\,(c) for a Lorentz TEM image and Sec.\,\ref{Sec:Methods} about synthesis details). Similar studies have been carried out using other UTEM techniques, such as pulsed electron guns or delay-line detectors \cite{Moeller2020, Moeller2022, WEELS2022113392}, allowing a direct comparison with the ultrafast TEM setup developed here.\\
The experimental data are compared to micromagnetic simulations (see Sec.\,\ref{Sec:Methods}) performed with the mumax$^3$ toolbox \cite{Vansteenkiste2014}.
\begin{figure}[!hb]
    \includegraphics[width=0.48\textwidth]{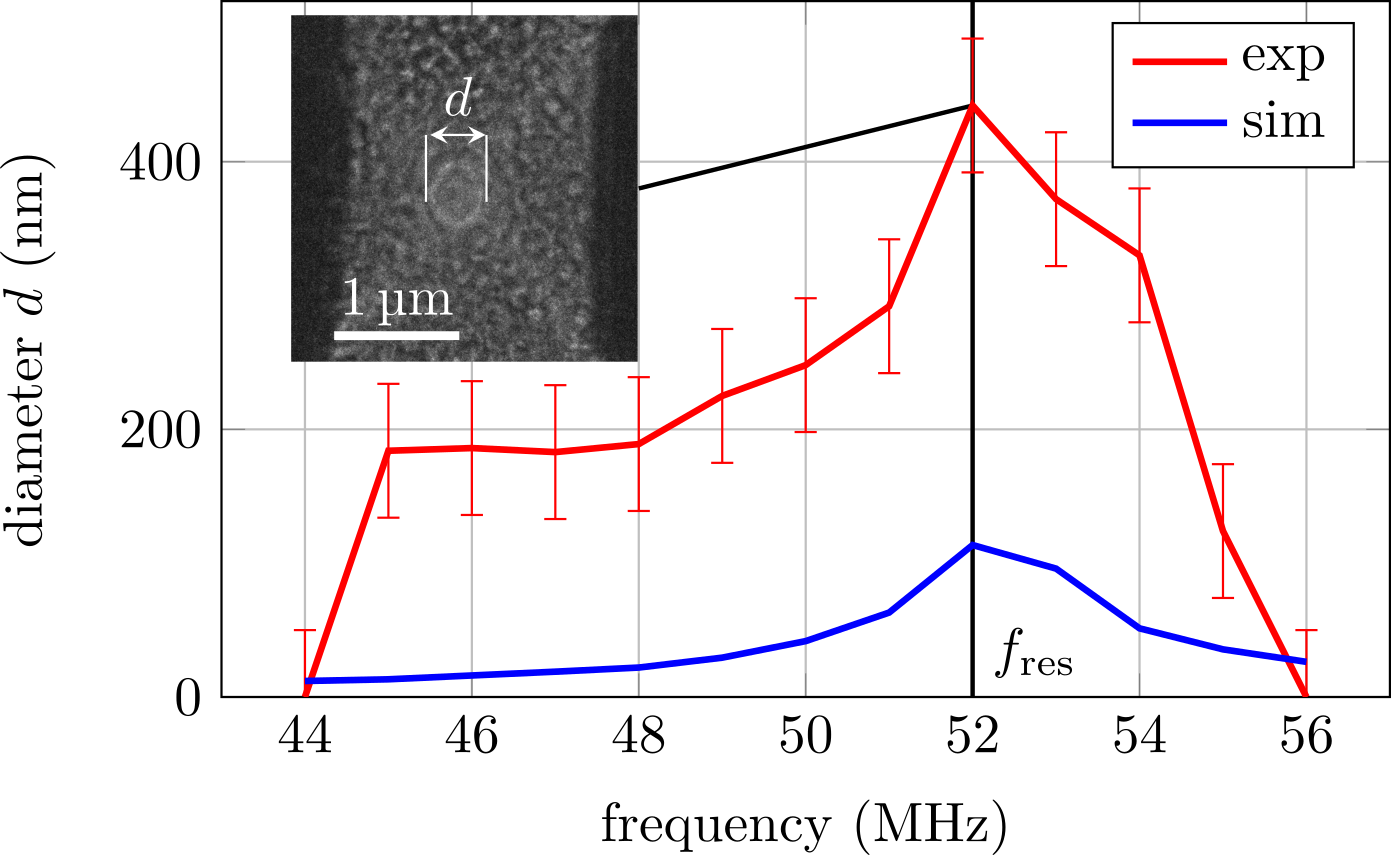}
    \caption{Resonance curve of the gyrating vortex core in a Landau magnetization pattern. The resonance frequency $f_{\text{res}}$ of the experimental (red) and simulated (blue) curves is $52\,\text{MHz}$. The inset shows a time-averaged LTEM image of the vortex-core trajectory at $f_{\text{res}}$.}
    \label{fig:resonance}
\end{figure}\\
The magnetic ground state of the rectangular permalloy film corresponds to a Landau pattern consisting of four magnetic domains separated by 90$^{\circ}$ domain walls and a vortex core in the center (see Fig.\,1\,(a), bottom). The domain walls as well as the vortex core generate image contrast in Lorentz transmission electron microscopy (LTEM). This mode guarantees magnetic-field-free conditions in the sample plane and is sensitive to spatial magnetization variations (e.g., domain walls) via Fresnel phase contrast \cite{PHATAK2016107} (see Sec.\,\ref{Sec:Methods} for details). A simulated Landau magnetization pattern of the thin film is shown at the bottom of Fig.\,\ref{fig:scheme}\,(a), while a corresponding LTEM image clearly showing the domain walls and the vortex core is depicted in Fig.\,\ref{fig:scheme}\,(c).\\
\begin{figure}[!hb]
    \includegraphics[width=0.48\textwidth]{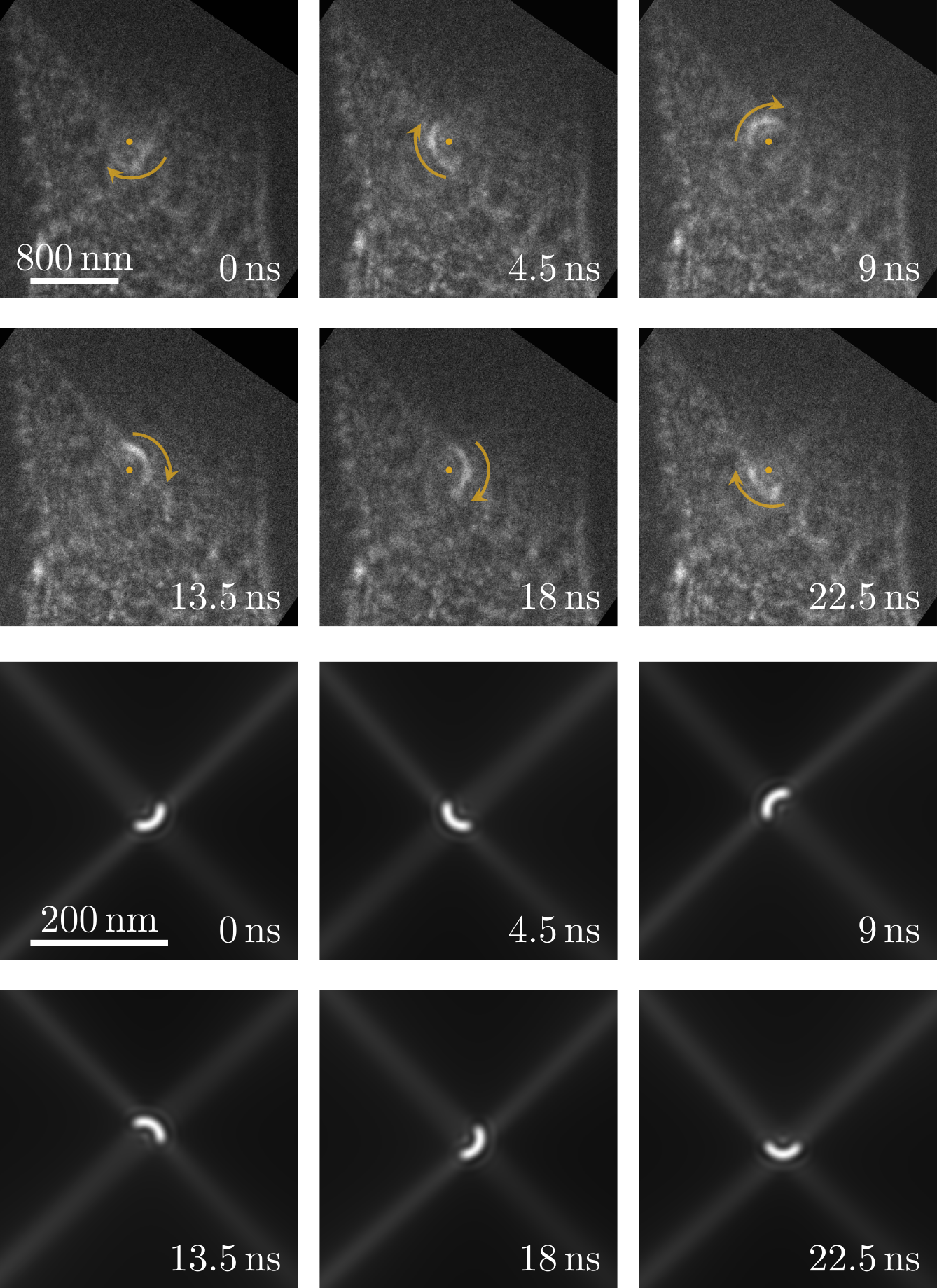}
    \caption{Time-resolved LTEM images (upper part) and corresponding simulations (lower part) of the vortex-core motion at six time steps. The vortex core was driven with a 50\,MHz alternating current close to the resonance frequency. Note that the scale bars differ between experimental and simulated results, reflecting the different orbit diameters discussed in the text.}
    \label{fig:UTEM_exp}
\end{figure}
The Au contacts shown in Fig.\,\ref{fig:scheme}\,(c) are used to electrically bias the Py thin film via a custom-made RF-capable TEM sample holder. The electrical current becomes spin-polarized within the different domains of the Landau pattern, inducing magnetization changes via spin-transfer torque (STT) \cite{Tatara2004, Zhang_Li_2004}. In the case of the Landau pattern, a current pulse causes a lateral shift of the vortex core at the center, followed by relaxation via gyration back to the initial state \cite{Moeller2020}. The characteristic frequency $f_{\text{res}}$ and damping of the gyration are geometry- and material-dependent and depend on magnetic properties such as exchange stiffness and anisotropy. Biasing the thin film with a harmonic current at the resonance frequency $f_{\text{res}}$, on the other hand, leads, after a transient of about 100\,ns, to a dynamical steady-state circular motion of the vortex core around the initial position (see inset in Fig.\,\ref{fig:resonance}). Off-resonance biasing reduces the gyration amplitude.\\
To determine the resonance frequency of the Landau pattern, the diameter $d$ of the circular motion was measured from time-averaged LTEM images at different bias frequencies. The harmonic bias was generated by an RF signal generator outputting a level corresponding to a nominal current density in the permalloy sample of $j=8\times 10^9\,\frac{\text{A}}{\text{m}^2}$. While the measured resonance frequency $f_{\text{res}}=52\,\text{MHz}$ agrees well with the simulations, the experimentally observed gyration diameter $d$ is significantly larger than in the simulated data. This discrepancy could be attributed to contributions from the induced magnetic field surrounding the Py film and the contacts neglected in the simulations (Oersted field). Other possible reasons include reduced surface magnetization due to oxidation or a decreasing thickness of the sputtered Py film toward the edges.\\
To image the time-resolved vortex gyration, the stroboscopic scheme shown in Fig.\,\ref{fig:scheme} was implemented in the TEM. The electron beam was periodically deflected onto the sample for short ($\approx 6\,$ns) time windows at a 50\,MHz repetition rate. The vortex core was driven by a harmonic current at the same frequency using a second RF generator synchronized with the one that drives the deflector. The phase shift between the deflector current and the pump current driving the vortex core was swept in steps corresponding to a time delay of $\approx 2.2\,$ns, while LTEM images were acquired with an exposure time of 1.5\,s. These frames were combined into a video (see Supplementary Video~1); snapshots thereof are shown in Fig.\,\ref{fig:UTEM_exp} together with the corresponding LTEM simulations. We note that the achieved time resolution is limited by the simplified setup shown in Fig.\,\ref{fig:scheme} without a chopping aperture (see Supplementary Information for details on the achievable time resolution in an improved setup).\\
The positive contrast of the magnetic textures in the underfocused LTEM images indicates a counterclockwise magnetization circulation of the Landau pattern (circularity $c=1$). The clockwise gyration of the vortex core then implies negative polarity $p=-1$ (anti-parallel orientation of the vortex-core magnetization with respect to the electron beam) when analyzing the dynamics with micromagnetics or analytically by a generalized Krüger equation \cite{Krueger2007}.
The upper part of the vortex trajectory follows an almost perfect half-circle, whereas it is deformed in the lower-left part due to a material defect or grain boundary which the vortex core avoids. Similar behavior was observed by Möller et al. \cite{Moeller2022}, who identified the tendency of gyrating vortex cores to avoid larger grains in Py.\\
The avoided location in the lower-left part is also reflected in the velocity distribution of the vortex core derived from the contrast in the LTEM images (see Fig.\,\ref{fig:speed} and Sec.\,\ref{Sec:Methods} for details).
While the average velocity of the vortex core is $38\,\frac{\text{m}}{\text{s}}$, it increases up to $46\,\frac{\text{m}}{\text{s}}$ when the vortex core moves around the unfavorable defect position on the sample. The measured velocity agrees with values obtained in other studies when accounting for different resonance frequencies due to different sample geometries \cite{Moeller2020, Moeller2022, Bolte_2008}. Furthermore, it is far below the critical velocity of $250$\,--\,$330\,\frac{\text{m}}{\text{s}}$, where the vortex-core configuration becomes unstable due to nonlinear effects \cite{Lee2008, Vansteenkiste2009}.
\section{Conclusion}
We developed miniaturized magnetic multipole deflectors with lateral dimensions of several tens of \textmu m that are switchable on sub-nanosecond timescales. These charged-particle-optical devices are fabricated using wafer-scale lithography. The deflectors provide beam deflection angles of 300\,\textmu rad at 80\,keV and exhibit an almost linear, hysteresis-free switching behavior at low frequencies. Importantly, unusually strong switching is observed at discrete radio frequencies in the GHz regime. These frequencies were identified as magnonic resonances mediated by magnetic stripe domains in the pole pieces of the deflectors which can be tuned by changing the pole piece material or geometry. Exploiting and tuning the frequency of the magnon-enhanced deflection power is crucial to enable magnetic switching at GHz frequencies and, consequently, to realize UTEM setups with sub-nanosecond time resolution.\\
By integrating the miniaturized deflectors into the condenser system of a TEM, the gyration of a magnetic vortex core residing in the center of a Landau pattern was imaged in a time-resolved manner, demonstrating the suitability of the approach for UTEM applications. The acquired dataset provides insight into the velocity and direction of the vortex motion as well as the effect of material defects on the dynamics.\\
These findings demonstrate the considerable potential of miniaturized deflectors for UTEM applications. In improved electron-optical setups (see Supplementary Information), the time resolution can reach the picosecond range at high pulse repetition rates in the GHz regime, thereby reducing acquisition times. The flexible lithographic fabrication paves the way for miniaturized quadrupoles, which can be used as fast-switchable two-dimensional deflectors or line-focusing elements. The latter enables independent control of pulse length and repetition rate, alternative UTEM modes such as ultrafast focusing in LTEM, and the combination of several multipoles into complex miniaturized charged-particle-optical devices.
\section{Methods}\label{Sec:Methods}
\textbf{Device Fabrication:}
The micro-optical elements are fabricated on the wafer scale using the following lithography and sputter-coating techniques. First, a chromium mask is deposited onto the backside of a 200\,\textmu m-thick Si wafer, with openings that define 30\,\textmu m-wide aperture holes, which are etched into the wafer in a later step. On the front side, 200\,nm-thick Cu conducting paths are structured such that they pass close to the aperture openings. In the direct vicinity of the aperture holes, a 10\,nm-thick Platinum adhesion layer and 800\,nm-thick soft-magnetic Py pole pieces are deposited on top of the Cu stripes. Finally, the aperture openings are etched through the wafer from the backside using a Bosch process.\\\\\
\textbf{Magneto-Optical Kerr Effect Microscopy:}
The MOKE measurements were conducted using a home-built wide-field Kerr microscope based on a Zeiss polarizing optical microscope equipped with $10\times/0.25$ and $100\times/1.3$ oil-immersion objectives (magnification/numerical aperture). The hysteresis loops were measured over a magnetic field range of $\pm 25\,\text{mT}$, using the fully magnetized state at the start of the sweep as a reference image (image subtraction technique).
\\\\
\textbf{Electron Deflection:}
The deflection power of the devices was measured in the TEM by integrating the deflector into the sample plane, applying an alternating current from a Siglent SSG5000X RF signal generator, and recording the resulting deflection angle. The nominal current amplitude was set to 125\,mA and the frequency was swept from 1\,MHz to 5\,GHz with logarithmic step size. The TEM was operated at 80\,keV in LTEM diffraction mode to guarantee magnetic-field-free conditions in the sample plane. To resolve beam deflections in the sub-mrad range, a large camera length of 18 m was chosen.\\\\
\textbf{Ferromagnetic Resonance Spectroscopy:}
Frequency swept ferromagnetic resonance experiments were carried out with a home-made setup based on a vector network analyzer (PNA-X from Keysight Technologies) continuously operational in the frequency range of $0-67$\,GHz. Magnetic fields were generated using a superconducting optical magnet system from Oxford instruments (Spectromag). A coplanar waveguide with the sample attached to it (see Extended Data Fig.\,\ref{fig:fmr_scheme} for a scheme) was introduced into a $^{4}$He variable-temperature insert integrated into the magnet system. The microwave magnetic field generated by the coplanar waveguide $B_{\text{RF}}$ was perpendicular to the static magnetic field $\text{\textmu}_0H_{\text{stat}}$. As can be seen in Extended Data Fig.\,\ref{fig:fmr_thickness}, there is a noticeable dependence of the ferromagnetic resonance response on the pole-piece height $h$. Both the width of the domain regime and the number of resonance branches change significantly when increasing the pole-piece height from $h=300\,$nm to $h=500\,$nm and $h=800\,$nm.
\\\\
\textbf{Sample Preparation:}
The Py thin film hosting the Landau pattern whose dynamics was investigated in the UTEM experiment was fabricated in the following way. Using wet chemical etching in potassium hydroxide, a $50\,\text{\textmu m} \times 50\,\text{\textmu m}$ window was etched through the silicon wafer, leaving behind a free-standing silicon nitride (SiN) membrane. After that photolithography and sputter coating were employed to structure the Py (Ni$_{80}$, Fe$_{20}$) thin film ($5\,\text{\textmu m}\times 5\,\text{\textmu m}\times 33\,$nm) on the SiN membrane. In order to electrically bias the sample, gold contacts were patterned subsequently on top of the edges of the permalloy film in a second photolithography step. In a final step, the gold contacts were electrically connected to the PCB of the sample holder by wire bonding.\\\\
\textbf{Micromagnetic Simulations Details:}
The magnetization of the Py thin film under an external bias current was simulated using the mumax$^3$ code (v3.11.1) \cite{Vansteenkiste2014}. The simulations are based on a numerical solution of the Landau--Lifshitz--Gilbert equation, incorporating spin-transfer torques induced by spin-polarized bias currents via the Zhang--Li model \cite{Zhang_Li_2004}. To reproduce the sample geometry with good accuracy, the shape of the thin film was extracted from the LTEM images and expanded to a film thickness of 33\,nm, which was extracted from high resolution TEM images of a cross section of the thin film (see Extended Data Fig.\,\ref{fig:Py_film_cross_section}). The simulation volume was set to $5\,\text{\textmu m}\times 5\,\text{\textmu m}\times 33\,$nm with an in-plane pixel size of 3.25\,nm, well below the exchange length of permalloy ($\approx 5\,$nm). The magnetization was found to be constant along the out-of-plane direction; therefore, the film was only sampled with one pixel in that direction to minimize computational cost. The following material parameters for sputtered Py (Ni$_{80}$, Fe$_{20}$) were assumed: (i) saturation magnetization $M_{\text{sat}}=800\,\frac{\text{kA}}{\text{m}}$ \cite{berganza2022}, (ii) exchange stiffness $A_{\text{ex}}=11\times 10^{-12}\,\frac{\text{J}}{\text{m}}$ \cite{berganza2022}, and (iii) Gilbert damping $\alpha=0.005$ \cite{Schoen2017}. The simulations were performed for bias-current frequencies ranging from 44\,MHz to 56\,MHz in steps of 1\,MHz. Each simulation started from the magnetic ground state of the sample and covered a time interval of 700\,ns after switching on the bias current. From the calculated magnetization distribution, LTEM images were simulated at a defocus of 2\,\textmu m using the PyLorentz toolbox \cite{McCray2021}.\\\\
\textbf{Ultrafast Transmission Electron Microscopy:}
The UTEM setup used to record the gyration of the vortex core is based on blanking the beam on and off the sample while driving the vortex in a synchronized fashion (see Fig.\,1\,(a)). In our experiments, a Siglent SSG5000X RF signal generator was used to drive the deflector integrated into the C2 aperture plane of a FEI Titan$^3$ 80-300 double-corrected TEM. The sample was biased by a Rigol DSG3000B RF signal generator synchronized with the Siglent device. The TEM was operated in Lorentz-mode at 300\,kV to ensure magnetic field fee conditions in the sample plane. The defocus to create Fresnel phase contrast at the domain walls was set to a negative value of -13.73\,mm to obtain positive contrast.\\\\
\textbf{Determination of the Vortex Core Velocity:}
The velocity of the vortex core was determined from the contrast relations between the frames of the UTEM dataset. In a first step, all frames of the UTEM dataset were averaged to obtain a time averaged image of the motion. This image was polar-transformed (unwrapped) with respect to the center of the orbital vortex core trajectory. From the polar transformed image, the radius as well as the value of the brightest pixel (corresponds to the vortex core position) was extracted and set in relation to the total circumference of the orbital trajectory and the circulation time of the vortex core.
\bibliographystyle{achemso}
\bibliography{Bib}

\providecommand{\latin}[1]{#1}
\makeatletter
\providecommand{\doi}
  {\begingroup\let\do\@makeother\dospecials
  \catcode`\{=1 \catcode`\}=2 \doi@aux}
\providecommand{\doi@aux}[1]{\endgroup\texttt{#1}}
\makeatother
\providecommand*\mcitethebibliography{\thebibliography}
\csname @ifundefined\endcsname{endmcitethebibliography}
  {\let\endmcitethebibliography\endthebibliography}{}
\begin{mcitethebibliography}{38}
\providecommand*\natexlab[1]{#1}
\providecommand*\mciteSetBstSublistMode[1]{}
\providecommand*\mciteSetBstMaxWidthForm[2]{}
\providecommand*\mciteBstWouldAddEndPuncttrue
  {\def\EndOfBibitem{\unskip.}}
\providecommand*\mciteBstWouldAddEndPunctfalse
  {\let\EndOfBibitem\relax}
\providecommand*\mciteSetBstMidEndSepPunct[3]{}
\providecommand*\mciteSetBstSublistLabelBeginEnd[3]{}
\providecommand*\EndOfBibitem{}
\mciteSetBstSublistMode{f}
\mciteSetBstMaxWidthForm{subitem}{(\alph{mcitesubitemcount})}
\mciteSetBstSublistLabelBeginEnd
  {\mcitemaxwidthsubitemform\space}
  {\relax}
  {\relax}

\bibitem[Lobastov \latin{et~al.}(2005)Lobastov, Srinivasan, and
  Zewail]{doi:10.1073/pnas.0502607102}
Lobastov,~V.~A.; Srinivasan,~R.; Zewail,~A.~H. Four-dimensional ultrafast
  electron microscopy. \emph{Proceedings of the National Academy of Sciences}
  \textbf{2005}, \emph{102}, 7069--7073\relax
\mciteBstWouldAddEndPuncttrue
\mciteSetBstMidEndSepPunct{\mcitedefaultmidpunct}
{\mcitedefaultendpunct}{\mcitedefaultseppunct}\relax
\EndOfBibitem
\bibitem[Feist \latin{et~al.}(2017)Feist, Bach, {Rubiano da Silva}, Danz,
  Möller, Priebe, Domröse, Gatzmann, Rost, Schauss, Strauch, Bormann, Sivis,
  Schäfer, and Ropers]{FEIST201763}
Feist,~A.; Bach,~N.; {Rubiano da Silva},~N.; Danz,~T.; Möller,~M.;
  Priebe,~K.~E.; Domröse,~T.; Gatzmann,~J.~G.; Rost,~S.; Schauss,~J.;
  Strauch,~S.; Bormann,~R.; Sivis,~M.; Schäfer,~S.; Ropers,~C. Ultrafast
  transmission electron microscopy using a laser-driven field emitter:
  Femtosecond resolution with a high coherence electron beam.
  \emph{Ultramicroscopy} \textbf{2017}, \emph{176}, 63--73, 70th Birthday of
  Robert Sinclair and 65th Birthday of Nestor J. Zaluzec PICO 2017 – Fourth
  Conference on Frontiers of Aberration Corrected Electron Microscopy\relax
\mciteBstWouldAddEndPuncttrue
\mciteSetBstMidEndSepPunct{\mcitedefaultmidpunct}
{\mcitedefaultendpunct}{\mcitedefaultseppunct}\relax
\EndOfBibitem
\bibitem[Houdellier \latin{et~al.}(2018)Houdellier, Caruso, Weber, Kociak, and
  Arbouet]{HOUDELLIER2018128}
Houdellier,~F.; Caruso,~G.; Weber,~S.; Kociak,~M.; Arbouet,~A. Development of a
  high brightness ultrafast Transmission Electron Microscope based on a
  laser-driven cold field emission source. \emph{Ultramicroscopy}
  \textbf{2018}, \emph{186}, 128--138\relax
\mciteBstWouldAddEndPuncttrue
\mciteSetBstMidEndSepPunct{\mcitedefaultmidpunct}
{\mcitedefaultendpunct}{\mcitedefaultseppunct}\relax
\EndOfBibitem
\bibitem[Barwick \latin{et~al.}(2009)Barwick, Flannigan, and
  Zewail]{Barwick2009}
Barwick,~B.; Flannigan,~D.~J.; Zewail,~A.~H. Photon-induced near-field electron
  microscopy. \emph{Nature} \textbf{2009}, \emph{462}, 902--906\relax
\mciteBstWouldAddEndPuncttrue
\mciteSetBstMidEndSepPunct{\mcitedefaultmidpunct}
{\mcitedefaultendpunct}{\mcitedefaultseppunct}\relax
\EndOfBibitem
\bibitem[Yurtsever \latin{et~al.}(2012)Yurtsever, van~der Veen, and
  Zewail]{doi:10.1126/science.1213504}
Yurtsever,~A.; van~der Veen,~R.~M.; Zewail,~A.~H. Subparticle Ultrafast
  Spectrum Imaging in 4D Electron Microscopy. \emph{Science} \textbf{2012},
  \emph{335}, 59--64\relax
\mciteBstWouldAddEndPuncttrue
\mciteSetBstMidEndSepPunct{\mcitedefaultmidpunct}
{\mcitedefaultendpunct}{\mcitedefaultseppunct}\relax
\EndOfBibitem
\bibitem[Cremons \latin{et~al.}(2016)Cremons, Plemmons, and
  Flannigan]{Cremons2016}
Cremons,~D.~R.; Plemmons,~D.~A.; Flannigan,~D.~J. Femtosecond electron imaging
  of defect-modulated phonon dynamics. \emph{Nature Communications}
  \textbf{2016}, \emph{7}, 11230\relax
\mciteBstWouldAddEndPuncttrue
\mciteSetBstMidEndSepPunct{\mcitedefaultmidpunct}
{\mcitedefaultendpunct}{\mcitedefaultseppunct}\relax
\EndOfBibitem
\bibitem[Park \latin{et~al.}(2009)Park, Baskin, Barwick, Kwon, and
  Zewail]{PARK20097}
Park,~H.~S.; Baskin,~J.~S.; Barwick,~B.; Kwon,~O.-H.; Zewail,~A.~H. 4D
  ultrafast electron microscopy: Imaging of atomic motions, acoustic
  resonances, and moiré fringe dynamics. \emph{Ultramicroscopy} \textbf{2009},
  \emph{110}, 7--19\relax
\mciteBstWouldAddEndPuncttrue
\mciteSetBstMidEndSepPunct{\mcitedefaultmidpunct}
{\mcitedefaultendpunct}{\mcitedefaultseppunct}\relax
\EndOfBibitem
\bibitem[Rubiano~da Silva \latin{et~al.}(2018)Rubiano~da Silva, M\"oller,
  Feist, Ulrichs, Ropers, and Sch\"afer]{PhysRevX.8.031052}
Rubiano~da Silva,~N.; M\"oller,~M.; Feist,~A.; Ulrichs,~H.; Ropers,~C.;
  Sch\"afer,~S. Nanoscale Mapping of Ultrafast Magnetization Dynamics with
  Femtosecond Lorentz Microscopy. \emph{Phys. Rev. X} \textbf{2018}, \emph{8},
  031052\relax
\mciteBstWouldAddEndPuncttrue
\mciteSetBstMidEndSepPunct{\mcitedefaultmidpunct}
{\mcitedefaultendpunct}{\mcitedefaultseppunct}\relax
\EndOfBibitem
\bibitem[M{\"o}ller \latin{et~al.}(2020)M{\"o}ller, Gaida, Sch{\"a}fer, and
  Ropers]{Moeller2020}
M{\"o}ller,~M.; Gaida,~J.~H.; Sch{\"a}fer,~S.; Ropers,~C. Few-nm tracking of
  current-driven magnetic vortex orbits using ultrafast Lorentz microscopy.
  \emph{Communications Physics} \textbf{2020}, \emph{3}, 36\relax
\mciteBstWouldAddEndPuncttrue
\mciteSetBstMidEndSepPunct{\mcitedefaultmidpunct}
{\mcitedefaultendpunct}{\mcitedefaultseppunct}\relax
\EndOfBibitem
\bibitem[Reisbick \latin{et~al.}(2022)Reisbick, Han, Liu, Zhao, Montgomery,
  Jing, Gokhale, Gorman, Lau, and Zhu]{REISBICK2022}
Reisbick,~S.~A.; Han,~M.-G.; Liu,~C.; Zhao,~Y.; Montgomery,~E.; Jing,~C.;
  Gokhale,~V.~J.; Gorman,~J.~J.; Lau,~J.~W.; Zhu,~Y. Stroboscopic ultrafast
  imaging using RF strip-lines in a commercial transmission electron
  microscope. \emph{Ultramicroscopy} \textbf{2022}, \emph{235}, 113497\relax
\mciteBstWouldAddEndPuncttrue
\mciteSetBstMidEndSepPunct{\mcitedefaultmidpunct}
{\mcitedefaultendpunct}{\mcitedefaultseppunct}\relax
\EndOfBibitem
\bibitem[Reisbick \latin{et~al.}(2023)Reisbick, Pofelski, Han, Liu, Montgomery,
  Jing, Sawada, and Zhu]{REISBICK2023}
Reisbick,~S.~A.; Pofelski,~A.; Han,~M.-G.; Liu,~C.; Montgomery,~E.; Jing,~C.;
  Sawada,~H.; Zhu,~Y. Characterization of transverse electron pulse trains
  using RF powered traveling wave metallic comb striplines.
  \emph{Ultramicroscopy} \textbf{2023}, \emph{249}, 113733\relax
\mciteBstWouldAddEndPuncttrue
\mciteSetBstMidEndSepPunct{\mcitedefaultmidpunct}
{\mcitedefaultendpunct}{\mcitedefaultseppunct}\relax
\EndOfBibitem
\bibitem[Gaida \latin{et~al.}(2024)Gaida, Louren{\c{c}}o-Martins, Sivis,
  Rittmann, Feist, Garc{\'i}a~de Abajo, and Ropers]{Gaida2024}
Gaida,~J.~H.; Louren{\c{c}}o-Martins,~H.; Sivis,~M.; Rittmann,~T.; Feist,~A.;
  Garc{\'i}a~de Abajo,~F.~J.; Ropers,~C. Attosecond electron microscopy by
  free-electron homodyne detection. \emph{Nature Photonics} \textbf{2024},
  \emph{18}, 509--515\relax
\mciteBstWouldAddEndPuncttrue
\mciteSetBstMidEndSepPunct{\mcitedefaultmidpunct}
{\mcitedefaultendpunct}{\mcitedefaultseppunct}\relax
\EndOfBibitem
\bibitem[Houdellier \latin{et~al.}(2019)Houdellier, Caruso, Weber, H\"ytch,
  Gatel, and Arbouet]{HOUDELLIER201926}
Houdellier,~F.; Caruso,~G.; Weber,~S.; H\"ytch,~M.; Gatel,~C.; Arbouet,~A.
  Optimization of off-axis electron holography performed with femtosecond
  electron pulses. \emph{Ultramicroscopy} \textbf{2019}, \emph{202},
  26--32\relax
\mciteBstWouldAddEndPuncttrue
\mciteSetBstMidEndSepPunct{\mcitedefaultmidpunct}
{\mcitedefaultendpunct}{\mcitedefaultseppunct}\relax
\EndOfBibitem
\bibitem[Llopart \latin{et~al.}(2022)Llopart, Alozy, Ballabriga, Campbell,
  Casanova, Gromov, Heijne, Poikela, Santin, Sriskaran, Tlustos, and
  Vitkovskiy]{Llopart_2022}
Llopart,~X.; Alozy,~J.; Ballabriga,~R.; Campbell,~M.; Casanova,~R.; Gromov,~V.;
  Heijne,~E.; Poikela,~T.; Santin,~E.; Sriskaran,~V.; Tlustos,~L.;
  Vitkovskiy,~A. Timepix4, a large area pixel detector readout chip which can
  be tiled on 4 sides providing sub-200 ps timestamp binning. \emph{Journal of
  Instrumentation} \textbf{2022}, \emph{17}, C01044\relax
\mciteBstWouldAddEndPuncttrue
\mciteSetBstMidEndSepPunct{\mcitedefaultmidpunct}
{\mcitedefaultendpunct}{\mcitedefaultseppunct}\relax
\EndOfBibitem
\bibitem[Verhoeven \latin{et~al.}(2018)Verhoeven, {van Rens}, Kieft, Mutsaers,
  and Luiten]{VERHOEVEN2018}
Verhoeven,~W.; {van Rens},~J.; Kieft,~E.; Mutsaers,~P.; Luiten,~O. High quality
  ultrafast transmission electron microscopy using resonant microwave cavities.
  \emph{Ultramicroscopy} \textbf{2018}, \emph{188}, 85--89\relax
\mciteBstWouldAddEndPuncttrue
\mciteSetBstMidEndSepPunct{\mcitedefaultmidpunct}
{\mcitedefaultendpunct}{\mcitedefaultseppunct}\relax
\EndOfBibitem
\bibitem[Lassise \latin{et~al.}(2012)Lassise, Mutsaers, and
  Luiten]{Lassise2012}
Lassise,~A.; Mutsaers,~P. H.~A.; Luiten,~O.~J. Compact, low power radio
  frequency cavity for femtosecond electron microscopy. \emph{Review of
  Scientific Instruments} \textbf{2012}, \emph{83}, 043705\relax
\mciteBstWouldAddEndPuncttrue
\mciteSetBstMidEndSepPunct{\mcitedefaultmidpunct}
{\mcitedefaultendpunct}{\mcitedefaultseppunct}\relax
\EndOfBibitem
\bibitem[Harrison \latin{et~al.}(2015)Harrison, Hwang, Paydar, Wu, Threlkeld,
  Rosenzweig, Musumeci, and Candler]{Harrison.2015}
Harrison,~J.; Hwang,~Y.; Paydar,~O.; Wu,~J.; Threlkeld,~E.; Rosenzweig,~J.;
  Musumeci,~P.; Candler,~R. High-gradient microelectromechanical system
  quadrupole electromagnets for particle beam focusing and steering.
  \emph{Phys. Rev. ST Accel. Beams} \textbf{2015}, \emph{18}, 023501\relax
\mciteBstWouldAddEndPuncttrue
\mciteSetBstMidEndSepPunct{\mcitedefaultmidpunct}
{\mcitedefaultendpunct}{\mcitedefaultseppunct}\relax
\EndOfBibitem
\bibitem[Huber \latin{et~al.}(2022)Huber, Kern, Karnaushenko, Eisner, Lepucki,
  Thampi, Mirhajivarzaneh, Becker, Kang, Baunack, B{\"u}chner, Karnaushenko,
  Schmidt, and Lubk]{Huber.2022}
Huber,~R.; Kern,~F.; Karnaushenko,~D.~D.; Eisner,~E.; Lepucki,~P.; Thampi,~A.;
  Mirhajivarzaneh,~A.; Becker,~C.; Kang,~T.; Baunack,~S.; B{\"u}chner,~B.;
  Karnaushenko,~D.; Schmidt,~O.~G.; Lubk,~A. Tailoring electron beams with
  high-frequency self-assembled magnetic charged particle micro optics.
  \emph{Nature Communications} \textbf{2022}, \emph{13}, 3220\relax
\mciteBstWouldAddEndPuncttrue
\mciteSetBstMidEndSepPunct{\mcitedefaultmidpunct}
{\mcitedefaultendpunct}{\mcitedefaultseppunct}\relax
\EndOfBibitem
\bibitem[Lutsch and Plies(2002)Lutsch, and Plies]{Lutsch.2002}
Lutsch,~R.; Plies,~E. Initial resolution measurements of miniaturized
  electrostatic lenses for LVSEM. \emph{Ultramicroscopy} \textbf{2002},
  \emph{93}, 339--345\relax
\mciteBstWouldAddEndPuncttrue
\mciteSetBstMidEndSepPunct{\mcitedefaultmidpunct}
{\mcitedefaultendpunct}{\mcitedefaultseppunct}\relax
\EndOfBibitem
\bibitem[Shedd \latin{et~al.}(1993)Shedd, Schmid, and Fink]{Shedd.1993}
Shedd,~G.~M.; Schmid,~H.; Fink,~H.-W. Building a micrometer-scale electrostatic
  lens by hand. \emph{Ultramicroscopy} \textbf{1993}, \emph{48}, 43--48\relax
\mciteBstWouldAddEndPuncttrue
\mciteSetBstMidEndSepPunct{\mcitedefaultmidpunct}
{\mcitedefaultendpunct}{\mcitedefaultseppunct}\relax
\EndOfBibitem
\bibitem[Hubert and Sch{\"a}fer(1998)Hubert, and Sch{\"a}fer]{Hubert1998}
Hubert,~A.; Sch{\"a}fer,~R. \emph{Magnetic domains: the analysis of magnetic
  microstructures}; Springer Science \& Business Media, 1998\relax
\mciteBstWouldAddEndPuncttrue
\mciteSetBstMidEndSepPunct{\mcitedefaultmidpunct}
{\mcitedefaultendpunct}{\mcitedefaultseppunct}\relax
\EndOfBibitem
\bibitem[Wang \latin{et~al.}(2025)Wang, Wang, Liu, Li, Wang, Xu, Pan, and
  Cao]{Wang2025}
Wang,~X.; Wang,~C.; Liu,~M.; Li,~K.; Wang,~R.; Xu,~J.; Pan,~L.; Cao,~D.
  Anisotropy-engineered stripe-domain permalloy films for broadband multimode
  microwave resonance. \emph{Phys. Rev. Appl.} \textbf{2025}, \emph{24},
  064057\relax
\mciteBstWouldAddEndPuncttrue
\mciteSetBstMidEndSepPunct{\mcitedefaultmidpunct}
{\mcitedefaultendpunct}{\mcitedefaultseppunct}\relax
\EndOfBibitem
\bibitem[M\"oller \latin{et~al.}(2022)M\"oller, Gaida, and Ropers]{Moeller2022}
M\"oller,~M.; Gaida,~J.~H.; Ropers,~C. Pinning and gyration dynamics of
  magnetic vortices revealed by correlative Lorentz and bright-field imaging.
  \emph{Phys. Rev. Res.} \textbf{2022}, \emph{4}, 013027\relax
\mciteBstWouldAddEndPuncttrue
\mciteSetBstMidEndSepPunct{\mcitedefaultmidpunct}
{\mcitedefaultendpunct}{\mcitedefaultseppunct}\relax
\EndOfBibitem
\bibitem[We{\ss}els \latin{et~al.}(2022)We{\ss}els, Däster, Murooka, Zingsem,
  Migunov, Kruth, Finizio, Lu, Kovács, Oelsner, Müller-Caspary, Acremann, and
  Dunin-Borkowski]{WEELS2022113392}
We{\ss}els,~T.; Däster,~S.; Murooka,~Y.; Zingsem,~B.; Migunov,~V.; Kruth,~M.;
  Finizio,~S.; Lu,~P.-H.; Kovács,~A.; Oelsner,~A.; Müller-Caspary,~K.;
  Acremann,~Y.; Dunin-Borkowski,~R.~E. Continuous illumination picosecond
  imaging using a delay line detector in a transmission electron microscope.
  \emph{Ultramicroscopy} \textbf{2022}, \emph{233}, 113392\relax
\mciteBstWouldAddEndPuncttrue
\mciteSetBstMidEndSepPunct{\mcitedefaultmidpunct}
{\mcitedefaultendpunct}{\mcitedefaultseppunct}\relax
\EndOfBibitem
\bibitem[Vansteenkiste \latin{et~al.}(2014)Vansteenkiste, Leliaert, Dvornik,
  Helsen, Garcia-Sanchez, and {Van Waeyenberge}]{Vansteenkiste2014}
Vansteenkiste,~A.; Leliaert,~J.; Dvornik,~M.; Helsen,~M.; Garcia-Sanchez,~F.;
  {Van Waeyenberge},~B. {The design and verification of Mumax3}. \emph{AIP
  Advances} \textbf{2014}, \emph{4}, 107133\relax
\mciteBstWouldAddEndPuncttrue
\mciteSetBstMidEndSepPunct{\mcitedefaultmidpunct}
{\mcitedefaultendpunct}{\mcitedefaultseppunct}\relax
\EndOfBibitem
\bibitem[Phatak \latin{et~al.}(2016)Phatak, Petford-Long, and {De
  Graef}]{PHATAK2016107}
Phatak,~C.; Petford-Long,~A.; {De Graef},~M. Recent advances in Lorentz
  microscopy. \emph{Current Opinion in Solid State and Materials Science}
  \textbf{2016}, \emph{20}, 107--114\relax
\mciteBstWouldAddEndPuncttrue
\mciteSetBstMidEndSepPunct{\mcitedefaultmidpunct}
{\mcitedefaultendpunct}{\mcitedefaultseppunct}\relax
\EndOfBibitem
\bibitem[Tatara and Kohno(2004)Tatara, and Kohno]{Tatara2004}
Tatara,~G.; Kohno,~H. Theory of Current-Driven Domain Wall Motion: Spin
  Transfer versus Momentum Transfer. \emph{Phys. Rev. Lett.} \textbf{2004},
  \emph{92}, 086601\relax
\mciteBstWouldAddEndPuncttrue
\mciteSetBstMidEndSepPunct{\mcitedefaultmidpunct}
{\mcitedefaultendpunct}{\mcitedefaultseppunct}\relax
\EndOfBibitem
\bibitem[Zhang and Li(2004)Zhang, and Li]{Zhang_Li_2004}
Zhang,~S.; Li,~Z. Roles of Nonequilibrium Conduction Electrons on the
  Magnetization Dynamics of Ferromagnets. \emph{Phys. Rev. Lett.}
  \textbf{2004}, \emph{93}, 127204\relax
\mciteBstWouldAddEndPuncttrue
\mciteSetBstMidEndSepPunct{\mcitedefaultmidpunct}
{\mcitedefaultendpunct}{\mcitedefaultseppunct}\relax
\EndOfBibitem
\bibitem[Kr\"uger \latin{et~al.}(2007)Kr\"uger, Drews, Bolte, Merkt,
  Pfannkuche, and Meier]{Krueger2007}
Kr\"uger,~B.; Drews,~A.; Bolte,~M.; Merkt,~U.; Pfannkuche,~D.; Meier,~G.
  Harmonic oscillator model for current- and field-driven magnetic vortices.
  \emph{Phys. Rev. B} \textbf{2007}, \emph{76}, 224426\relax
\mciteBstWouldAddEndPuncttrue
\mciteSetBstMidEndSepPunct{\mcitedefaultmidpunct}
{\mcitedefaultendpunct}{\mcitedefaultseppunct}\relax
\EndOfBibitem
\bibitem[Bolte \latin{et~al.}(2008)Bolte, Meier, Kr{\"u}ger, Drews, Eiselt,
  Bocklage, Bohlens, Tyliszczak, Vansteenkiste, Van~Waeyenberge, Chou, Puzic,
  and Stoll]{Bolte_2008}
Bolte,~M.; Meier,~G.; Kr{\"u}ger,~B.; Drews,~A.; Eiselt,~R.; Bocklage,~L.;
  Bohlens,~S.; Tyliszczak,~T.; Vansteenkiste,~A.; Van~Waeyenberge,~B.;
  Chou,~K.~W.; Puzic,~A.; Stoll,~H. Time-Resolved X-Ray Microscopy of
  Spin-Torque-Induced Magnetic Vortex Gyration. \emph{Phys. Rev. Lett.}
  \textbf{2008}, \emph{100}, 176601\relax
\mciteBstWouldAddEndPuncttrue
\mciteSetBstMidEndSepPunct{\mcitedefaultmidpunct}
{\mcitedefaultendpunct}{\mcitedefaultseppunct}\relax
\EndOfBibitem
\bibitem[Lee \latin{et~al.}(2008)Lee, Kim, Yu, Choi, Guslienko, Jung, and
  Fischer]{Lee2008}
Lee,~K.-S.; Kim,~S.-K.; Yu,~Y.-S.; Choi,~Y.-S.; Guslienko,~K.~Y.; Jung,~H.;
  Fischer,~P. Universal Criterion and Phase Diagram for Switching a Magnetic
  Vortex Core in Soft Magnetic Nanodots. \emph{Phys. Rev. Lett.} \textbf{2008},
  \emph{101}, 267206\relax
\mciteBstWouldAddEndPuncttrue
\mciteSetBstMidEndSepPunct{\mcitedefaultmidpunct}
{\mcitedefaultendpunct}{\mcitedefaultseppunct}\relax
\EndOfBibitem
\bibitem[Vansteenkiste \latin{et~al.}(2009)Vansteenkiste, Chou, Weigand,
  Curcic, Sackmann, Stoll, Tyliszczak, Woltersdorf, Back, Sch{\"u}tz, and
  Van~Waeyenberge]{Vansteenkiste2009}
Vansteenkiste,~A.; Chou,~K.~W.; Weigand,~M.; Curcic,~M.; Sackmann,~V.;
  Stoll,~H.; Tyliszczak,~T.; Woltersdorf,~G.; Back,~C.~H.; Sch{\"u}tz,~G.;
  Van~Waeyenberge,~B. X-ray imaging of the dynamic magnetic vortex core
  deformation. \emph{Nature Physics} \textbf{2009}, \emph{5}, 332--334\relax
\mciteBstWouldAddEndPuncttrue
\mciteSetBstMidEndSepPunct{\mcitedefaultmidpunct}
{\mcitedefaultendpunct}{\mcitedefaultseppunct}\relax
\EndOfBibitem
\bibitem[Berganza \latin{et~al.}(2022)Berganza, Fernandez-Roldan, Jaafar,
  Asenjo, Guslienko, and Chubykalo-Fesenko]{berganza2022}
Berganza,~E.; Fernandez-Roldan,~J.~A.; Jaafar,~M.; Asenjo,~A.; Guslienko,~K.;
  Chubykalo-Fesenko,~O. 3D quasi-skyrmions in thick cylindrical and dome-shape
  soft nanodots. \emph{Scientific Reports} \textbf{2022}, \emph{12}, 3426\relax
\mciteBstWouldAddEndPuncttrue
\mciteSetBstMidEndSepPunct{\mcitedefaultmidpunct}
{\mcitedefaultendpunct}{\mcitedefaultseppunct}\relax
\EndOfBibitem
\bibitem[Schoen \latin{et~al.}(2017)Schoen, Lucassen, Nembach, Koopmans, Silva,
  Back, and Shaw]{Schoen2017}
Schoen,~M. A.~W.; Lucassen,~J.; Nembach,~H.~T.; Koopmans,~B.; Silva,~T.~J.;
  Back,~C.~H.; Shaw,~J.~M. Magnetic properties in ultrathin $3d$
  transition-metal binary alloys. II. Experimental verification of quantitative
  theories of damping and spin pumping. \emph{Phys. Rev. B} \textbf{2017},
  \emph{95}, 134411\relax
\mciteBstWouldAddEndPuncttrue
\mciteSetBstMidEndSepPunct{\mcitedefaultmidpunct}
{\mcitedefaultendpunct}{\mcitedefaultseppunct}\relax
\EndOfBibitem
\bibitem[McCray \latin{et~al.}(2021)McCray, Cote, Li, Petford-Long, and
  Phatak]{McCray2021}
McCray,~A.~R.; Cote,~T.; Li,~Y.; Petford-Long,~A.~K.; Phatak,~C. Understanding
  Complex Magnetic Spin Textures with Simulation-Assisted Lorentz Transmission
  Electron Microscopy. \emph{Phys. Rev. Appl.} \textbf{2021}, \emph{15},
  044025\relax
\mciteBstWouldAddEndPuncttrue
\mciteSetBstMidEndSepPunct{\mcitedefaultmidpunct}
{\mcitedefaultendpunct}{\mcitedefaultseppunct}\relax
\EndOfBibitem
\bibitem[Pohl \latin{et~al.}(2017)Pohl, Schneider, Zeiger, Rusz, Tiemeijer,
  Lazar, Nielsch, and Rellinghaus]{Pohl2017}
Pohl,~D.; Schneider,~S.; Zeiger,~P.; Rusz,~J.; Tiemeijer,~P.; Lazar,~S.;
  Nielsch,~K.; Rellinghaus,~B. Atom size electron vortex beams with selectable
  orbital angular momentum. \emph{Scientific Reports} \textbf{2017}, \emph{7},
  934\relax
\mciteBstWouldAddEndPuncttrue
\mciteSetBstMidEndSepPunct{\mcitedefaultmidpunct}
{\mcitedefaultendpunct}{\mcitedefaultseppunct}\relax
\EndOfBibitem
\bibitem[van Rens \latin{et~al.}(2018)van Rens, Verhoeven, Kieft, Mutsaers, and
  Luiten]{vanRens2018}
van Rens,~J. F.~M.; Verhoeven,~W.; Kieft,~E.~R.; Mutsaers,~P. H.~A.;
  Luiten,~O.~J. Dual mode microwave deflection cavities for ultrafast electron
  microscopy. \emph{Applied Physics Letters} \textbf{2018}, \emph{113},
  163104\relax
\mciteBstWouldAddEndPuncttrue
\mciteSetBstMidEndSepPunct{\mcitedefaultmidpunct}
{\mcitedefaultendpunct}{\mcitedefaultseppunct}\relax
\EndOfBibitem
\bibitem[Bongiovanni \latin{et~al.}(2025)Bongiovanni, van Rijt, Sh\'an\v{e}l,
  and Kieft]{Bongiovanni2025}
Bongiovanni,~G.; van Rijt,~M. M.~J.; Sh\'an\v{e}l,~O.; Kieft,~E.~R. Advancing
  ultrafast (S)TEM with the combination of an RF cavity and an electrostatic
  beam blanker. \emph{Structural Dynamics} \textbf{2025}, \emph{12},
  064303\relax
\mciteBstWouldAddEndPuncttrue
\mciteSetBstMidEndSepPunct{\mcitedefaultmidpunct}
{\mcitedefaultendpunct}{\mcitedefaultseppunct}\relax
\EndOfBibitem
\end{mcitethebibliography}
\section{Acknowledgments}
J.S., A.L., and J.V. acknowledge funding from the Horizon Europe framework programme for research and innovation under grant agreement No.~101094299. The authors acknowledge S.~Nestler, L.~Raith, and R.~Engelhard for their support in fabricating the micro-optics in the cleanroom. The authors gratefully acknowledge the computing time made available to them on the high-performance computer at the NHR Center of TU Dresden. This center is jointly supported by the Federal Ministry of Research, Technology and Space of Germany and the state governments participating in the NHR (www.nhr-verein.de/unsere-partner).
\section{Author Contributions}
J.S. conceptualized the UTEM experiment and the miniaturized blankers and developed the methodology. Furthermore, he contributed to data acquisition (UTEM and device characterization), validation, and analysis, including related software development and data visualization, and wrote the initial paper draft. M.H. recorded, validated, and analyzed UTEM and device-characterization data and wrote parts of the manuscript. A.L. conceptualized the miniaturized blankers, developed the methodology, analyzed the results, and reviewed and edited the manuscript. A.A. recorded, analyzed, and visualized the FMR data and wrote the FMR-related parts of the manuscript. N.G. and J.V. contributed to data acquisition (Timepix4 data) and manuscript review. I.S. performed and analyzed the MOKE experiments and reviewed the manuscript.
\section{Competing Interests}
The authors declare no competing interests.
\section{Data Availability}
The datasets generated and analyzed during the study will be deposited in OPARA (Open Access Repository and Archive, TU Dresden) and made publicly available under a CC BY 4.0 license upon publication. In the meantime, the data is available from the corresponding author upon reasonable request.
\section{Code Availability}
All simulation input files and analysis scripts used in this study will be deposited in OPARA (Open Access Repository and Archive, TU Dresden) and made publicly available under a CC BY 4.0 license upon publication. In the meantime, the code is available from the corresponding author upon reasonable request.
\clearpage
\section{Extended Data}
\begingroup
\setcounter{figure}{0}
\renewcommand{\figurename}{Extended Data Fig.}
\renewcommand{\thefigure}{\arabic{figure}}
\begin{figure}[!ht]
	\includegraphics[width=0.45\textwidth]{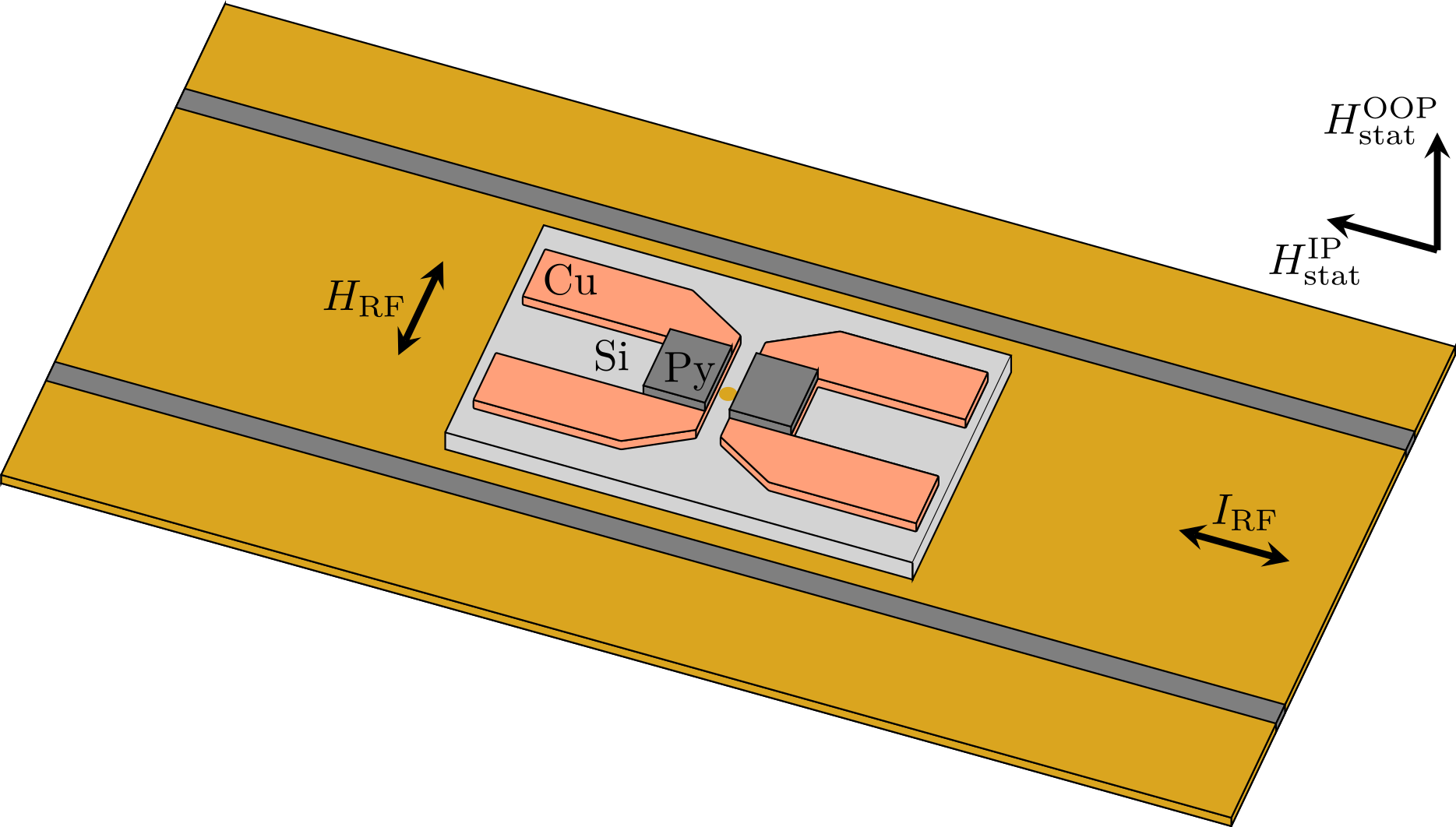}
	\caption{Schematic representation of the experimental setup for the FMR measurements. The absorption and phase shift of a RF current $I_\text{RF}$ and resulting Oersted field $H_\text{RF}$ by the soft magnetic permalloy pole pieces is measured at different external magnetic field $\text{\textmu}_0H_\text{stat}$ values and orientations.}
	\label{fig:fmr_scheme}
\end{figure}
\begin{figure}[!hb]
	\includegraphics[width=0.45\textwidth]{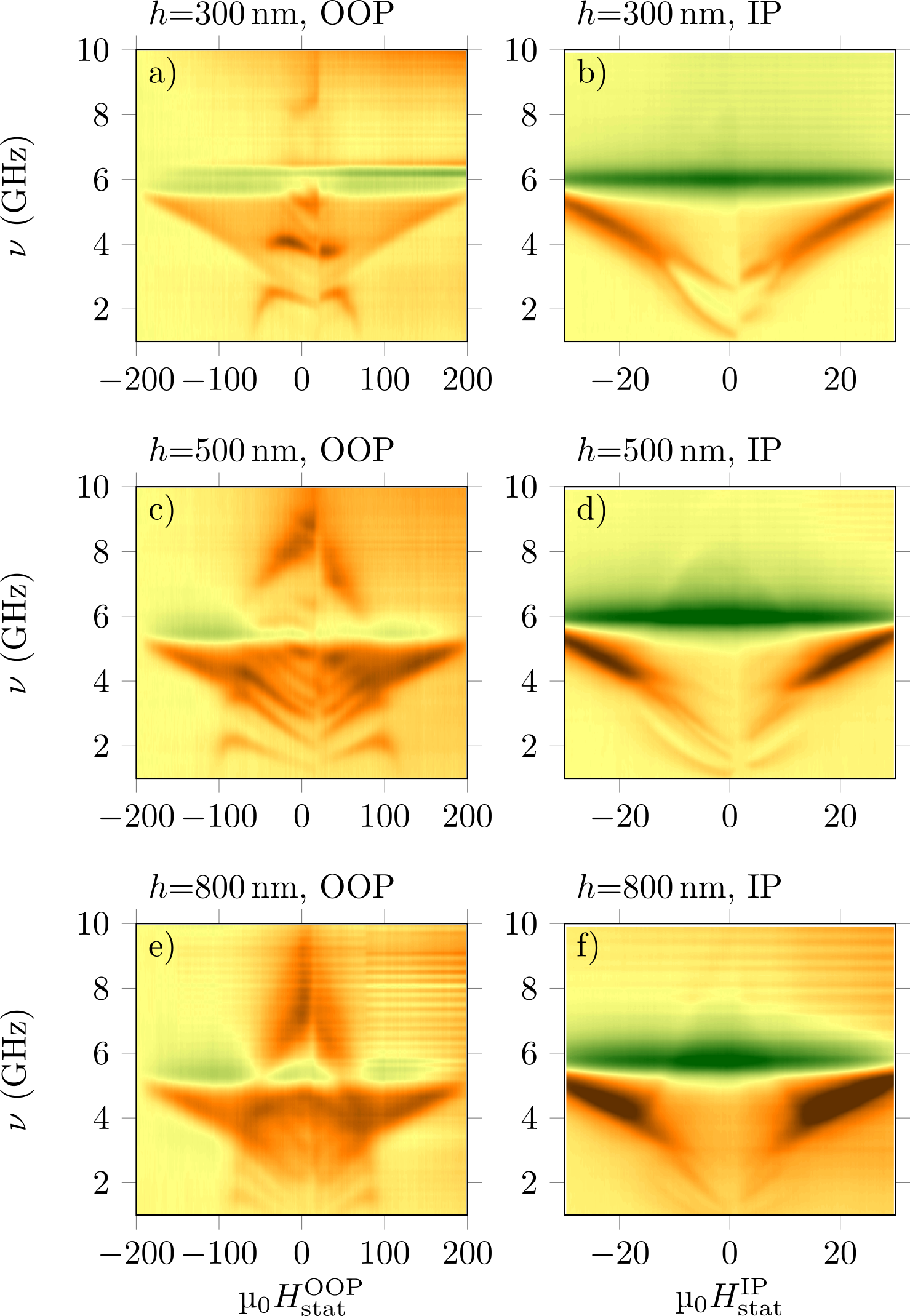}
	\caption{Dependence of the FMR response on the height $h$ of the pole pieces for two configurations: $\text{\textmu}_0H_{\text{stat}}$ being out of the structure plane (left) and in the structure plane (right).}
	\label{fig:fmr_thickness}
\end{figure}
\begin{figure}
	\includegraphics[width=0.45\textwidth]{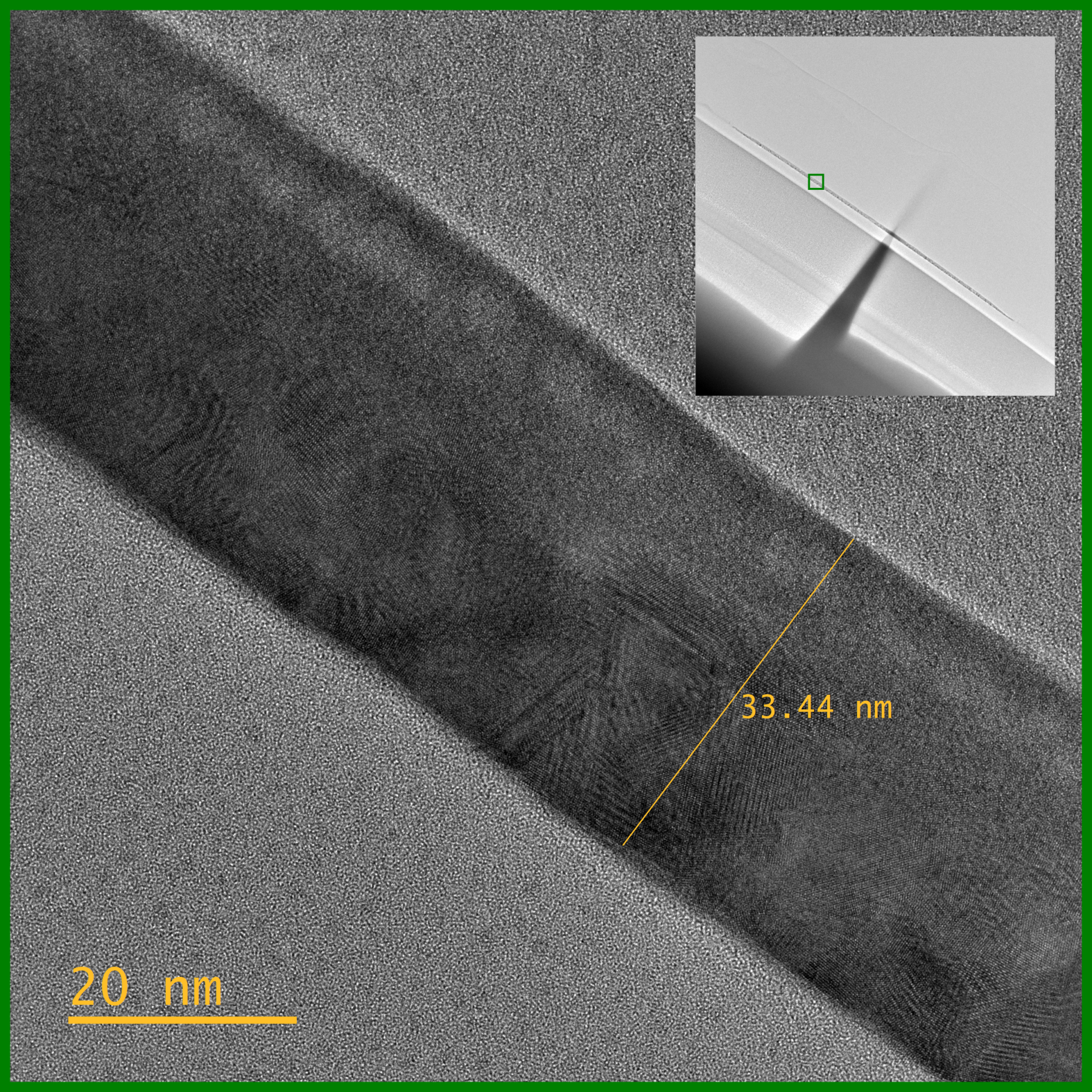}
	\caption{Focused Ion Beam (FIB)-produced cross section of a Py thin film sample. The position where the main image was captured is marked in the inset overview image.}
	\label{fig:Py_film_cross_section}
\end{figure}
\endgroup

\clearpage

\appendix
\setcounter{figure}{0} 
\renewcommand{\thefigure}{S\arabic{figure}}
\setcounter{section}{0} 
\renewcommand{\thesection}{S\arabic{section}}
\section{Time Resolved Electron Deflection}
\label{sec:ED}
\begin{figure}[!ht]
	\includegraphics[width=0.48\textwidth]{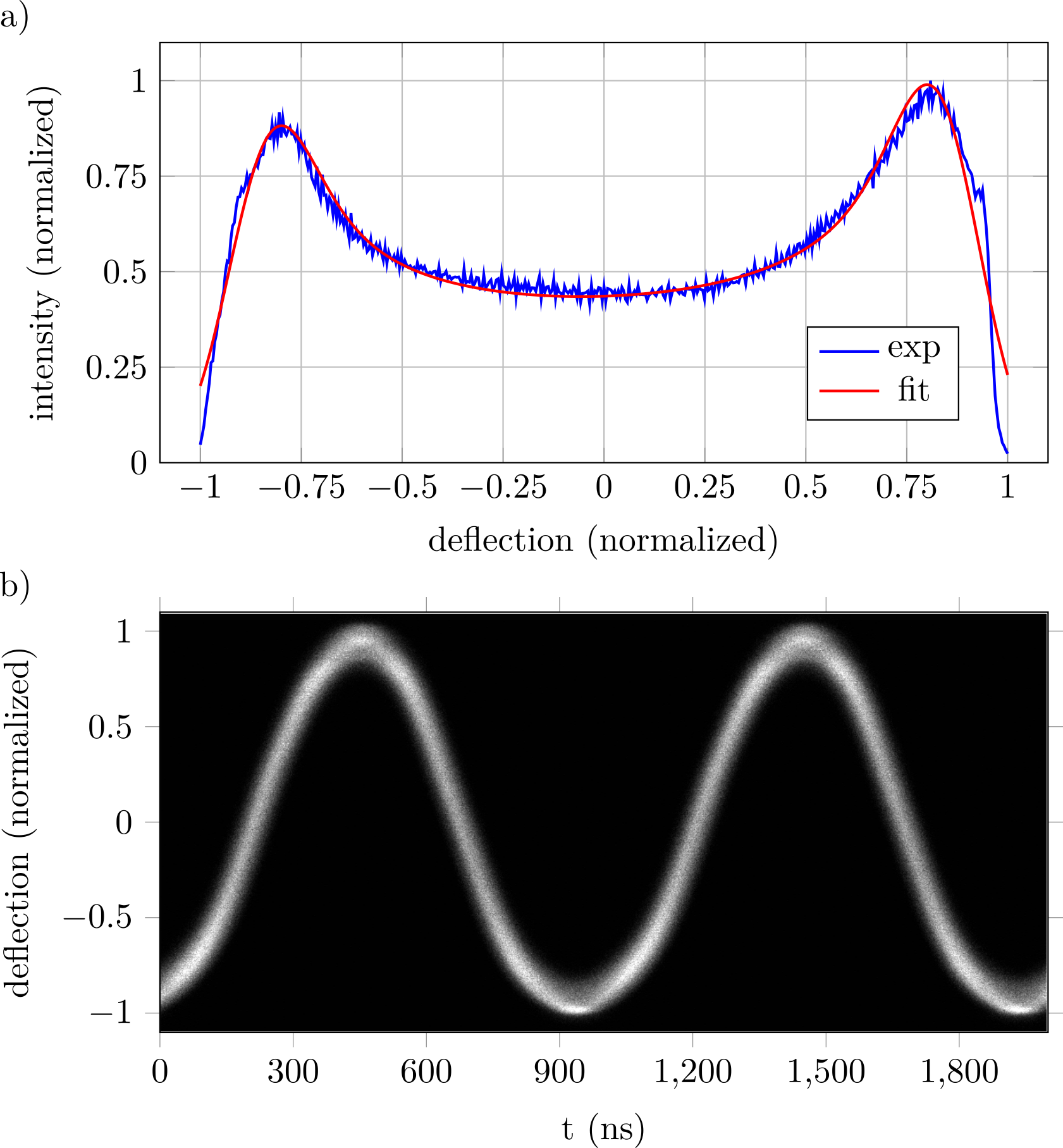}
	\caption{Time-resolved ED measurement at harmonic electron beam deflection of 1\,MHz. (a) Intensity profile of the beam oscillation, including a fit to the probability density of a slightly anharmonic oscillator. (b) Time-deflection map of two periods revealing the sinusoidal motion of the electron beam.}
	\label{fig:time_pix}
\end{figure}
To extend the ED measurements to time-resolved characterization, the deflection power of the devices was measured using a Timepix4 detector \cite{Llopart_2022}. The experiments were carried out at 300\,keV; apart from the acceleration voltage, the same microscopy settings as used for the ED measurements presented in the main text were used.\\
From time-averaged data, the deflection strength was extracted by averaging the signal perpendicular to the deflection direction and measuring the distance between the two maxima in the resulting intensity profiles (see Fig.\,\ref{fig:time_pix}\,(a) for an exemplary profile). The probability density of a slightly anharmonic oscillator $\left(f(x)=\frac{1}{\pi\sqrt{A^2-(x-x_0)^2} (1 + k(u - 1)))}\right)$, convolved with the probe function (Gaussian shape), was fitted to this profile and shows good agreement between experiment and model (see Fig.\,\ref{fig:time_pix}\,(a)). In the fitted formula, $A$ and $x_0$ denote the oscillation amplitude and the equilibrium position, respectively, $k$ parameterizes the deviation from harmonic motion ($k$ = 0 recovering the harmonic limit), and $u = (x-x_0)/A$ is the normalized displacement.\\
To observe the beam oscillation, time-resolved ED measurements were acquired with the Timepix4 detector operated in event-based mode. The sinusoidal motion of the deflector at 1\,MHz driving frequency was probed with $\approx$\,40\,ns time resolution. From this dataset, a time--deflection map was extracted (see Fig.\,\ref{fig:time_pix}\,(b)), revealing an almost perfect harmonic motion of the electron beam with a slightly elliptical trajectory and counterclockwise orientation (see Supplementary Video~2).
\section{Optimized UTEM Setup}
\label{sec:time_resolution}
The employed UTEM setup relies on deflecting the electron beam directly onto the sample and back in synchronization with the current driving the vortex core (see main text). This requires the bias frequency of the deflector to equal the bias frequency of the vortex core, thereby limiting the achievable time resolution to $\approx 6\,\text{ns}$. This limit can be extended by approximately two orders of magnitude by implementing an improved setup. Exploiting the three-condenser-lens illumination-forming optics of the FEI Titan TEM, which incorporates three apertures (C1--C3), the beam is made parallel in the C2 aperture plane hosting the beam blanker and focused to a point in the C3 aperture, thereby maximizing the shift induced by the deflection.
\begin{figure}[!hb]
	\includegraphics[width=0.35\textwidth]{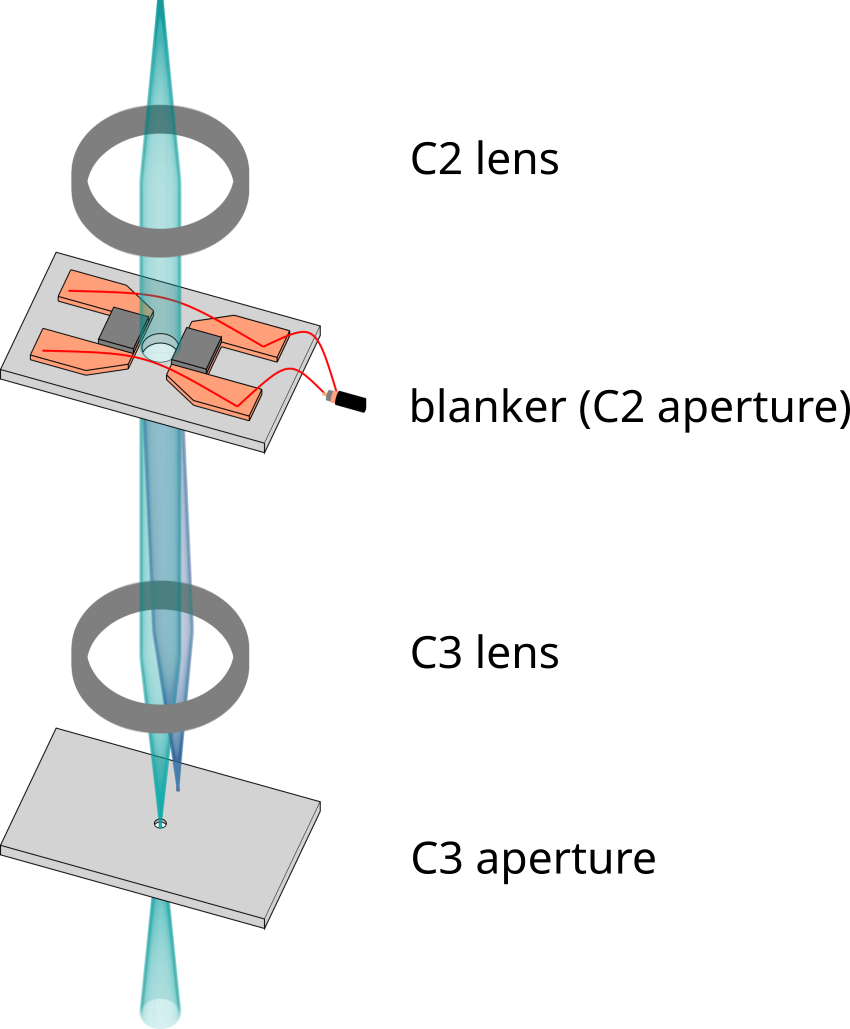}
	\caption{Scheme of a three condenser system and proposed beam settings for a UTEM setup integrating the deflector into the C2 aperture plane and chopping the beam by a small C3 aperture.}
	\label{fig:C2_C3_appendix}
\end{figure}
A small 5\,\textmu m aperture in the C3 plane then chops the beam (see Fig.\,\ref{fig:C2_C3_appendix} for a schematic), with a time resolution (i.e., beam-on-C3-aperture time) determined by the focal length of the C3 lens, the driving frequency of the deflector, and the deflection angle.\\
Considering an experimentally feasible deflection angle of 220\,\textmu rad at 80\,keV ($\approx$ 130 \textmu rad at 300\,keV) and 3\,GHz (see main text) and a lateral shift of $\approx 80\,\text{nm}$ in the C3 aperture plane per \textmu rad deflection angle in the C2 plane reported in Ref.~\cite{Pohl2017}, a pulse duration of the chopped beam down to $\approx 65\,$ps at high-GHz repetition rates can be realized at 300\,keV when using a commercially available 5\,\textmu m C3 aperture. Using even smaller custom-made apertures fabricated, e.g., by focused-ion-beam milling, could further reduce the time resolution to the picosecond range (e.g., a 250\,nm aperture corresponds to a 2\,ps time resolution).\\
When using a dipolar deflector, the pulse repetition rate is tied to the driving frequency of the beam blanker. Accordingly, processes requiring long relaxation times can only be probed at lower repetition rates. To overcome this constraint, one could use a quadrupolar micro-optics configuration operated as a 2D deflector. Biasing its independent channels with two synchronized harmonic signals of different phase and frequency (forming Lissajous figures) would allow the repetition rate to be controlled independently of the driving frequency, thereby decoupling time resolution and repetition time \cite{vanRens2018, Bongiovanni2025}.
\end{document}